\documentclass[1p]{elsarticle}
\usepackage{scalerel}
\usepackage{rotating}
\usepackage{amssymb}
\usepackage{amsmath}
\usepackage{algorithm, algorithmicx, algpseudocode}
\usepackage{pdfpages}
\usepackage{url}
\usepackage{lineno}
\usepackage{enumitem}
\usepackage{mathtools}
\usepackage{graphicx}
\usepackage{caption} 
\usepackage{booktabs}

\usepackage{subcaption}
\usepackage{array,multirow}
\usepackage{amsthm}
\usepackage{threeparttable}
\usepackage{mathtools}
\usepackage{booktabs}
\usepackage{amsmath}
\usepackage{geometry}
\usepackage{longtable}
\usepackage{pdflscape}
\usepackage{tabularx}
\usepackage{multicol}
\usepackage{float}
\usepackage{adjustbox}
\usepackage{tablefootnote}
\usepackage{lipsum}
\usepackage{algorithmicx}

\theoremstyle{definition}

\DeclareUnicodeCharacter{2212}{-}
\usepackage{tikz}
\usetikzlibrary{shapes.geometric, arrows}
\tikzstyle{decision} = [diamond, text centered, draw=black]
\usepackage{pgfplots}
\pgfplotsset{compat=1.8} 
\usepackage{pgfplotstable}
\usepackage{placeins}
\usetikzlibrary{patterns}
\usepackage{pgfplotstable}
\usepgfplotslibrary{statistics}

\usepackage{pst-platon}
\usetikzlibrary{folding}
\usepackage{multirow}
\usepackage{makecell} 
\usepackage{xcolor, soul}
\sethlcolor{yellow}
\biboptions{sort&compress}
\usepackage[colorlinks,citecolor=blue,linkcolor=blue]{hyperref}
\makeatletter
\pretocmd{\NAT@open}{\begingroup\color{\@citecolor}}{}{}
\apptocmd{\NAT@close}{\endgroup}{}{}
\makeatother
\usepackage{xstring}
\usepackage{hyperref}
\usepackage{natbib}
\usepackage{cleveref}
\usepackage{stfloats}
\usepackage[english]{babel}
\usepackage{colortbl}
\usepackage{xcolor}

\makeatletter
\def\ps@pprintTitle{%
  \let\@oddhead\@empty
  \let\@evenhead\@empty
  \let\@oddfoot\@empty
  \let\@evenfoot\@oddfoot
}
\makeatother
\newcommand{\com}[1]{\textcolor{black}{#1}}
\date{}

\begin{document}
\begin{frontmatter}
\title{An Efficient Image Digital Fingerprinting Scheme}
\author[aa]{Kanza Abdul Sattar}
 \ead{kanzasattar@math.qau.edu.pk}
\author[ab]{Ghulam Murtaza}
\ead{ghulam.murtaza@numl.edu.pk}
\author[ac]{Takreem Haider\corref{bb}}
 \ead{takreem.haider@ceme.nust.edu.pk}
 \author[ad]{Nikos Komninos}
 \ead{Nikos.Komninos.1@city.ac.uk} 
 \author[ae]{Umar Hayat}
 \ead{hayat.u@gust.edu.kw}  
 \cortext[bb]{Corresponding author}
 \address[aa]{Department of Mathematics, Quaid-i-Azam University, Islamabad 45320, Pakistan}
  \address[ab]{Department of Mathematics, National University of Modern Languages, Islamabad, Pakistan}
 \address[ac]{Department of Basic Sciences $\&$ Humanities, College of Electrical and Mechanical Engineering, National University of Sciences and Technology, Islamabad, Pakistan}
 \address[ad]{Department of Computer Science, 
School of Science and Technology,
City St George’s, University of London, UK }
 \address[ae]{Department of Computer Science, Gulf University for Science and Technology, Kuwait}
\begin{abstract}
Ensuring the security of multimedia data, particularly visual content, has become increasingly crucial in the digital age. Digital fingerprinting serves as a robust mechanism for verifying data integrity, identifying unique content, confirming authenticity, and detecting similarities to prevent unauthorized access, manipulation, and misuse of digital content. However, digital fingerprint schemes often struggle to balance cryptographic strength with computational efficiency. To address this, we propose a novel digital fingerprinting scheme that effectively balances security and computational efficiency by integrating NIST-approved elliptic curves with particle swarm optimization (PSO). This integration constructs an optimized pseudorandom number generator (PRNG), which, when combined with an improved Sattolo algorithm, generates a digital fingerprint code capable of confirming authorship, detecting tampering, and identifying approximate matches. The proposed fingerprinting scheme was rigorously evaluated using established metrics, including the NIST SP 800-22 randomness tests, entropy analysis, the number of pixels change rate (NPCR), and the unified average changing intensity (UACI). The generated fingerprint codes achieved entropy values ranging from 7.9972 to 7.9999, NPCR values between 99.5777\% and 99.6262\%, and UACI values from 33.3817\% to 33.6187\%, all nearing theoretical optima. These results underscore the robustness of the proposed fingerprint generation method, which demonstrates high randomness and computational efficiency without compromising security, surpassing conventional methods.


\end{abstract}
\end{frontmatter}

\section{Introduction}
Data security has become a critical concern due to the rapid expansion of communication networks and multimedia devices over the past few decades. Digital content, as a rich source of information, plays a vital role in network communication. Consequently, ensuring their security during transmission and storage is increasingly important. 
Among various approaches, digital fingerprinting~\cite{loukhaoukha2018efficient} is widely used for verifying data integrity, identifying unique content, confirming authenticity, and detecting similarities to prevent unauthorized access.
As a result, the development of a secure and efficient digital fingerprinting technique have become a major focus in recent years.

A wide range of techniques have been developed to protect private digital data based on different mathematical structures, including  computational geometry (e.g., Delaunay triangulation), signal processing frameworks (e.g., wavelet transforms), cryptographic frameworks (e.g., blockchain), data integrity verification methods (e.g., image hashing), nonlinear dynamic systems (e.g., chaotic maps),  and algebraic structures (e.g., Elliptic Curves (ECs)). 
ECs have gained significant popularity in modern cryptographic applications due to their efficiency, strong security, and resistance to various attacks. The preference for ECs over chaotic maps in cryptosystem design is largely attributed to the computational hardness of the Elliptic Curve Discrete Logarithm Problem (ECDLP). In addition, ECs offer the advantage of significantly smaller key sizes compared to traditional cryptosystems like Rivest–Shamir–Adleman (RSA), making them especially suitable for devices with limited resources.

In the design of secure cryptographic techniques, the pseudo-random number generator (PRNG) plays a critical role in key scheduling, permutation generation, and diffusion mechanisms. However, many conventional PRNGs, such as linear congruential generators, lack the statistical strength and entropy required for cryptographic applications. Although hardware-based random number generators offer high entropy, they can suffer from unpredictability or limited reproducibility, making them unsuitable for lightweight or embedded systems.
A key requirement for cryptographically secure PRNGs is a high sensitivity to initial conditions or seed values; small changes in the seed should produce entirely different output sequences. PRNGs that lack this sensitivity are vulnerable to attacks due to their deterministic and predictable behavior. Therefore, achieving high entropy, unpredictability, and statistical randomness is essential to ensure the security and robustness of cryptographic algorithms.
Furthermore, maintaining a balance between security and computational efficiency is crucial in the development of practical cryptographic algorithms. Despite advances in  digital fingerprinting schemes, many existing techniques continue to face challenges in achieving this balance effectively.

We propose a novel optimized  image digital fingerprinting using  particle swarm optimization (PSO) algorithm and EC encryption. Specifically, we used the National Institutes of Standards and Technology (NIST) recommended EC P-256 to construct a PRNG optimize using PSO to improve entropy and randomness. This PRNG is then used in a secure digital image fingerprinting scheme that further improves randomness in the output using an improved version of Sattolo algorithm.
Our major contributions are summarized as follows.
\begin{enumerate}
\item Development of a novel PRNG based on the NIST-recommended EC P-256, optimized using the PSO algorithm by maximizing entropy to enhance randomness.

\item Design of an efficient and secure digital image fingerprint that integrates optimized PRNG with improved randomness, achieving a balance between cryptographic strength and computational efficiency.

\item Comprehensive performance evaluation using standard cryptographic metrics, including NIST SP 800-22 randomness tests, histogram and correlation analysis, entropy calculation, differential attack resistance, and computational time complexity analysis
\end{enumerate}

The remainder of the paper is organized as follows. 
Section~\ref{relatedwork} provides an overview of the related work.
Section~\ref{pre} presents the essential preliminaries. In Section~\ref{RNG}, the design of the proposed pseudo-random number generator (PRNG) and the proposed digital fingerprinting scheme is presented.  Section~\ref{analysis} provides a comprehensive performance evaluation and security analysis. Finally, conclusions are drawn in Section~\ref{con}.

\section{Related Work}\label{relatedwork}
This section provides a comprehensive review of recent cryptographic techniques proposed in the literature, with a focus on digital fingerprinting and pseudorandom number generators.
\subsection{Digital Fingerprinting Techniques}
First, we discuss cryptographic techniques based on digital fingerprinting.
Digital fingerprinting has emerged as a crucial cryptographic technique to ensure secure communication of data in various digital systems.
Yang et al.~\cite{yang2013delaunay} proposed a fuzzy vault system that encrypts fingerprint features using the polar transformation and Delaunay triangles, enhancing robustness by using triangles instead of individual minutiae.
A novel fingerprint template protection scheme based on chaotic encryption using the logistic map  been proposed by 
Murillo et al.~\cite{murillo2015robust}, demonstrating its application in secure embedded systems through implementation on a 32-bit microcontroller. 
Loukhaoukha et al.~\cite{loukhaoukha2018efficient} proposed a fingerprint image cryptosystem that used Rubik's cube principle in the wavelet domain and block permutations to strengthen the security of the fingerprint-based system against replay attacks.
Ali et al.~\cite{ali2019polynomial}
proposed the polynomial vault technique, which secures fingerprint data using non-invertible transformations and user-specific key sets, allowing template regeneration if compromised.
Abdullahi et al.~\cite{abdullahi2020fractal}  proposed a secure hash generation method using Fourier–Mellin transform and fractal coding. The Fourier–Mellin transform creates a rotation-invariant matrix from a fingerprint image, and fractal coding compresses key features. Combining these fractal elements with minutiae blocks produces a compact hash, enhancing security and recognition performance.
To overcome the problem of distributing an enormous quantity of secret keys, Li~\cite{li2021fingerprint} proposed a fingerprint-related chaotic IEA that can resist chosen plaintext attack effectively.
Hamza et al.~\cite{djebli2023quantized}  proposed a cancellable fingerprint model using random projection and alignment-free techniques, securing SIFT descriptors with user-specific projections and a quantization scheme, combined with two-factor authentication.
Lui et al.~\cite{liu2024fingerprint},  designed a fingerprint image cryptosystem by combining two new one-dimensional chaotic systems, nonlinear functions, and rules with a dynamic ``X" model.
\com{Subramanian et al.~\cite{subramanian2024dynamical} explored the chaotic behavior of three-dimensional quadratic megastable oscillators, highlighting their multiple attractors and stability under varying conditions. These characteristics were further utilized to develop a biometric fingerprint image encryption scheme.
Hu et al.~\cite{hu2025enhanced} proposed a fingerprint template protection scheme based on a four-dimensional superchaotic system for key generation. The method integrates Hilbert curve-based pixel scrambling and dynamic DNA encoding to enhance encryption security.
Alghamazi et al.~\cite{alghamazi2025biometric} designed a biometric image encryption scheme based on a hyper-5D chaotic system to achieve strong encryption with a large key space and enhanced security.
Shikder et al.~\cite{shikder2025satellite} proposed an image encryption scheme for remote sensing images using partial Fourier transform properties for efficient encryption and full reconstruction. The method incorporates fingerprint-based keys, DNA encoding, and chaotic systems to achieve high security and robustness.}
These digital fingerprinting methods discussed above present a range of techniques for protecting fingerprint data, including robust hashing, cancellable templates, cryptographic transformations, and encryption. Each method addresses specific security challenges. When integrated, these
methods contribute to the development of secure fingerprint-based identification systems and establish a foundation for future research and the advancement of new biometric security frameworks.

\subsection{Pseudorandom Number Generators}
Pseudorandom number generators (PRNGs) play an important  role in cryptographic schemes, which provide secure and unpredictable sequences necessary  for  secure key generation and encryption.
We discuss image cryptosystems based on ECs and PRNG such as the cryptosystems presented in~\cite{hayat2019novel, ullah2021efficient, adhikari2022novel, azam2023novel, haider2023novel, azam2023towards, haider2024novel, MURTAZA2025104004, bilal2025efficient}. 
ECs play an important role in cryptographic applications due to their efficiency, robust security, and resistance to various attacks.
An algorithm based on ordered ECs was constructed in~\cite{hayat2019novel} to generate pseudorandom numbers. This approach is more efficient than earlier PRNGs based on ECs. However, the generator requires large space and time complexity, making it unsuitable for ECs over large primes. Ullah et al.~\cite{ullah2021efficient} proposed a PRNG based on an EC that is more effective and has better cryptographic features than~\cite{hayat2019novel}. However, because of high time and space complexity, it is not compatible with ECs over large primes. Adhikari et al.~\cite{adhikari2022novel} designed an ECC-based image encryption scheme for government authorities to secure image data transfer. Azam et al.~\cite{azam2023novel} used ECs and chaos theory to design a secure image encryption algorithm.
Haider et al.~\cite{haider2023novel} proposed an 
image encryption scheme using artificial bee colony optimization to optimize entropy and correlation. Additionally, an EC-based PRNG is designed that generates image-dependent random sequences to resist differential attacks. Azam et al.~\cite{azam2023towards},  introduced an asymmetric image encryption algorithm that incorporates an S-box generator with proven security against linear attacks.  Furthermore, Murtaza and Hayat~\cite{MURTAZA2025104004} introduced an EC-based image cryptosystem that is entirely dependent on a PRNG and a substitution-box (S-box) generator; the cryptosystem encrypts digital images of various sizes with strong cryptographic results. In~\cite{bilal2025efficient}, the authors constructed an encryption algorithm whose security is entirely based on an S-box generator, which is based on an EC and Mobius transformation.
These existing EC-based cryptosystems~\cite{hayat2019novel, ullah2021efficient, adhikari2022novel, azam2023novel, haider2023novel,   MURTAZA2025104004, bilal2025efficient} provide good security results, however, they are not based on NIST-approved ECs so their key sapce and security needs improvements.
 
  
\section{Preliminaries}\label{pre}

\subsection{Elliptic Curves Over Finite Field}
For a finite prime field $\mathbb{F}_p$ and integers $a,b \leq p $ where $p$ is a prime, an EC $E_{p}(a,b)$ is defined by the equation:
\begin{equation*}
y^2\equiv x^3+ax+b \pmod {p},
\end{equation*}
provided that the discriminant $4a^3+27b^2\neq 0 \pmod {p}$ to ensure that the $E_{p}(a,b)$ has no singular point over $\mathbb{F}_{p}$. The set of points of $E_{p}(a,b)$ is:
\begin{equation*}
E_{p}(a,b) =  \{(x,y)\in \mathbb{F}_{p}\times\mathbb{F}_{p}:~y^2\equiv x^3+ax+b\pmod{p}\} \cup \{\infty \}, \end{equation*}
where $\infty$ represents the point at infinity.

An EC  has two basic operations: addition and point doubling. Let $H_1=(x_{1},y_{1})$ and $H_2=(x_{2},y_{2})$ be points of an $E_{p}(a,b)$. Then, their addition is $H_3=(x_{3},y_{3})=(\lambda^2-x_{1}-x_{2},\lambda(x_{1}-x_{3})-y_{1})$ where $\lambda=\frac{y_{2}-y_{1}}{x_{2}-x_{1}}$ if $ x_2-x_1 \not\equiv 0 \pmod {p}$, and if $ x_2-x_1 \equiv 0 \pmod {p}$ with $y_1\neq 0$ then  $\lambda = \frac{3x_{1}^2+a}{2y_{1}^2}$.
\subsubsection{Mordell Elliptic Curve}
If $a=0$ then an EC $E_{p}(a,b)$ is said to be a Mordell elliptic curve (MEC) and denoted as $E_{p}(b)$. A MEC $E_{p}(b)$ has $p+1$ points with distinct y-coordinates if $ p\equiv 2 \pmod {3}$.

\subsection{Particle Swarm Optimization}
\begin{figure}[t!]
	\centering
	\includegraphics[width= 1\linewidth]{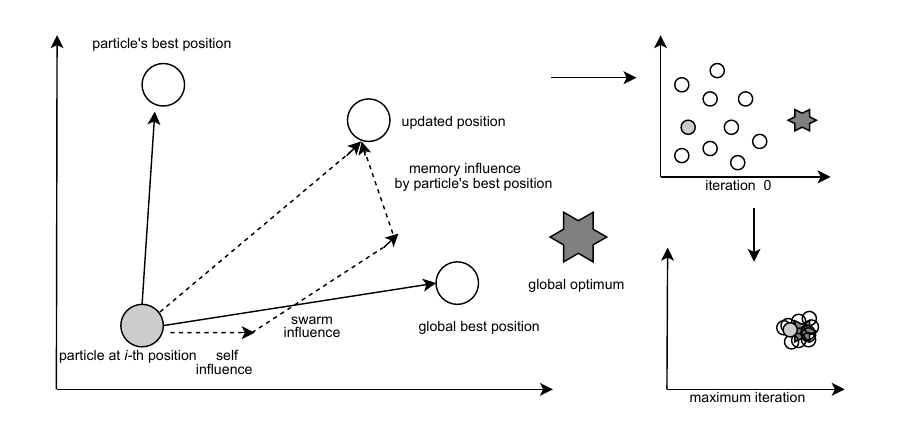}  
	\caption{Concept of PSO algorithm.}
	\label{fig:pso}
\end{figure}

The particle swarm optimization~(PSO) is a heuristic algorithm developed by Kennedy and Eberhart \cite{kennedy1995particle}. 
The core principle of PSO involves adjusting the velocity and position of particles in a swarm to align with the particle that has the best velocity and position within the group, as shown in Fig.~\ref{fig:pso}. We used PSO to generate three integers that generate optimized RNs. The proposed algorithm ensures the encryption procedure depends on the plain image by utilizing image-dependent initial positions for PSO particles. 

\subsection{Modified Sattolo Algorithm}	
Sattolo algorithm is a modified version of the Fisher-Yates algorithm, specifically designed to uniformly sample a cyclic permutation of $n$ numbers \cite{wilson2005overview}. It swaps elements in an array by randomly generating a number within predetermined bounds. {\color{black}The length $n$ cycle is generated by this algorithm to guarantee that each cycle results in a unique permutation and that each permutation has an equal probability of occurring.} The algorithm takes the identity permutation as input. At step, $i$ it takes a random integer, $a_i$ from $\{1,2,3,...,n-i+1\}$ then swaps the element at position, $a_i$ and $n-i+1$ produces a permutation $p_i$. The output permutation $p$ is permutation $p_n-1$. 

\begin{figure}[t!]
	\centering
	\includegraphics[width=1\textwidth]{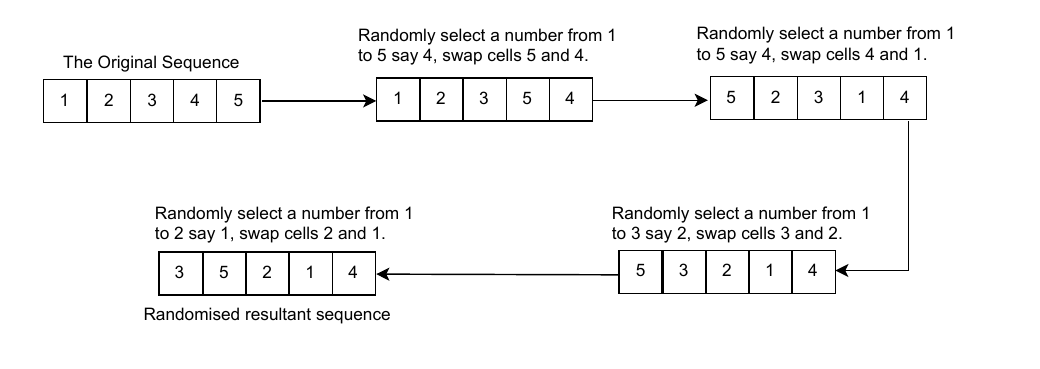}  
	\caption{An example of Sattolo algorithm.}
	\label{fig:sattolo}
\end{figure}

We used the Sattolo algorithm for scrambling  in proposed fingerprinting algorithm. Sattolo algorithm takes a random integer $a_i$ from $\{1,2,3,...,n-i+1\}$ in the $i$-th step for swapping. However, we use the sum of blocks instead of randomly selected number for swapping, which makes the permutation dependent on the input. A small change in the input creates a significant change in the permutation, which makes the proposed method secure against differential attacks. An example of Sattolo algorithm is given in Fig.~\ref{fig:sattolo}. 

\bigskip
\section{Proposed Image Fingerprinting Algorithm}\label{RNG}
In this section, we propose a novel optimized digital fingerprinting algorithm using PSO and ECs. The algorithm uses optimized RNs and the modified Satollo scrambling algorithm to enhance the randomness of the generated cipher image. 
The proposed fingerprinting algorithm comprises three primary phases: (1) generation of an optimized pseudorandom number sequence, (2) diffusion process, and (3) scrambling process. These phases collectively produce a fingerprinting code  to verify the authenticity and integrity of the input data.
The detailed implementation of each phase is described below.

\subsection{Proposed Pseudorandom Number Generator}\label{RNG1}
We propose an optimized PRNG that uses the EC P-256 and PSO algorithm. The EC P-256 is used to generate the initial sequence. The PSO is used to optimize that sequence to enhance the unpredictability and security of the PRNG. The detailed process for generating a random number sequence $R_{u\times v}$ corresponding to plain image, such as an image $I$ of size $u \times v$, is given below.
\subsubsection*{\com{Step 1:} Initialization}
First, we initialize the EC P-256 and PSO parameters.
Start by selecting an EC P-256 $E_{p}(a,b)$ with parameters $p,a,b$. Generate $u \times v$ distinct points on $E_{p}(a,b)$ to generate 
pseudorandom number sequence (PRN). Choose a random integer $t \in [1,p-1]$ to determine the PRN range. 
 To initialize the PSO parameters, we take $i$ particles each of dimension $n$. Then generate initial positions ($\delta_i =\alpha_i,\beta_i,\gamma_i$) for these particles using the image $I$. The PSO optimizes the initial position to generate RNs with high randomness. Suppose that we have two particles of dimension 3. For particle 1, we use the statistical properties of the image $I$ as the sum $\omega$, mean $\mu$, and median $\varpi$ of the image $I$. For particle 2, we use the dimension $u\times v$ of image $I$. Any change in the image will alter the sum, mean, and median of the image, resulting in different initial values. So, the PRN generated by these values will also be different, which makes IEA highly secure against differential attacks.
	\begin{equation}
		\delta_1 
		=(\omega, \mu, \varpi)~~~~~~~~~~~ \text{initial position of particle 1,}
	\end{equation}
	
	\begin{equation}
		\delta_2
		= (u, v, u\times v)~~~~~\text{ initial position of particle 2.}
	\end{equation}
	\\
	Then, we initialize the velocities $\nu_i,$ $i=1,2$  as in the following equations:
	\begin{equation}
		\nu_1 
		=(0.1,0.2,0.3)~~~~~~~\text{initial velocity of particle 1,}
	\end{equation}
	
	\begin{equation}
		\nu_2
		= (0.4,0.5,0.6)~~~~~\text{ initial velocity of particle 2.}
	\end{equation}
		
\subsubsection*{\com{Step 2:} Sequence Generation and Fitness Evaluation}
Now, using initial positions ($\delta_i =\alpha_i,\beta_i,\gamma_i$) and  generated points $(x,y)$ over the EC P-256, generate the RNs $ \varphi_i (j) $ for particles $i$ by the equation
	\begin{equation}\label{seq}
		\varphi_i (j) = \alpha_i~x_{j} + \beta_i~y_{j} + \gamma_i  \pmod{t},
	\end{equation}
	where $i=1,2$ and $j=1,2,...,u\times v$ (i.e., the length of the sequence).
	The fitness of every particle is assessed by computing the entropy of the generated RNs as 
	\begin{equation}
		fitness(i) = \text{Entropy} (\varphi(i)).
	\end{equation}
	
\subsubsection*{\com{Step 3:} Personal Best and Global Best Position}
 After fitness evaluation, we choose the personal best position $\sigma$ and global best position $\jmath$ for each particle, then we update the position and velocity of each particle accordingly.
	A particle's ``personal best position" $\sigma$ is the best position it has {\color{black}identified} since the start of the search. If a particle's current position has a higher fitness value than its previous one, it updates $\sigma$.
Any particle's best position during the whole swarm until the current iteration is the ``global best position" $\jmath$. All particles share $\jmath$, which helps to direct the swarm toward the optimum solution.
	Each particle updates its velocity and position based on $\sigma$ and $\jmath$ using Eq.~\ref{vu} and Eq.~\ref{pu}, respectively, which helps guide the particles  towards better solutions.
    
\subsubsection*{\com{Step 4:} Velocity and Position Update} 
The velocity of each particle is updated using the following equation:
\begin{equation} \label{vu}
	\nu_i(j+1) = z\nu_i(j)+\varsigma_1\tau_1(\sigma_i(j)-\delta_i(j))+\varsigma_2\tau_2(\jmath(j)-\delta_i(j)),
\end{equation}
where $z$ is the inertia weight (which helps balance the global search) with $0\leq z<1$,  $\varsigma_1$ is the cognitive coefficient and $ \varsigma_2 $ is the social coefficient with $\varsigma_1=\varsigma_2\neq0$ (all particles moved towards the average of personal and global best position), $\tau_1$ and $\tau_2$ are random numbers such that $0<\tau_1,\tau_2<1$.
The position of each particle is updated using the following equation:

\begin{equation} \label{pu}
	\delta_i(j+1) =\delta_i(j)+\nu_i(j+1),
\end{equation}\\
where $\nu_i(j)$ and $\delta_i(j)$ are the velocity and position of particle $i$ at the $j$-th iteration, respectively, and both are real numbers, i.e., $\nu_i(j), \delta_i(j) \in \mathbb{R}$.
 \subsubsection*{\com{Step 5:} Generation of Optimized Pseudorandom Number Sequence}
\begin{figure}
	\centering
	\includegraphics[width= \textwidth]{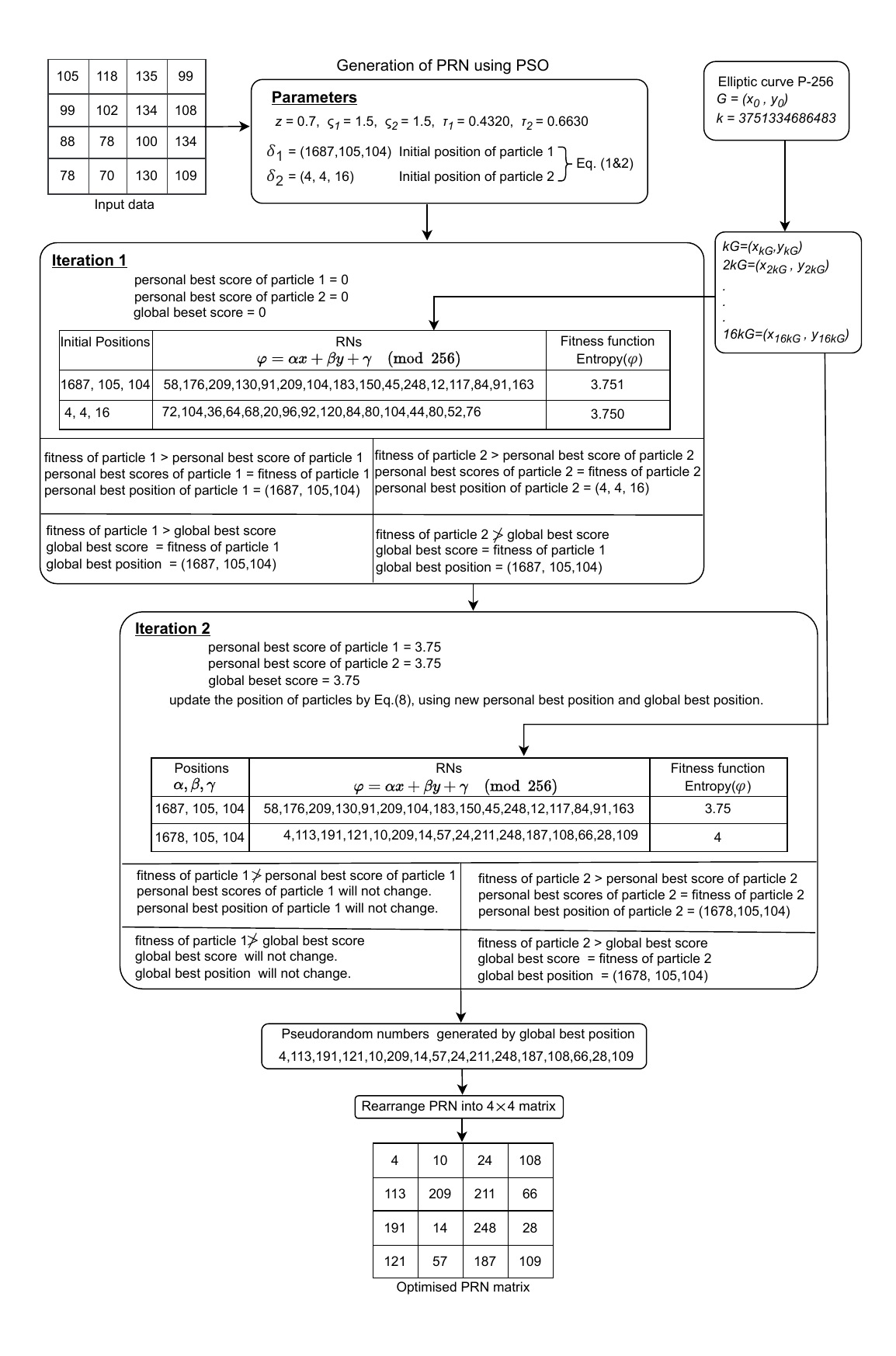}  
	\caption{An illustrative example of the proposed optimized PRN.}
	\label{fig:random number1}
\end{figure}

After the first iteration, we repeat the process of sequence generation, fitness evaluation, finding the personal and global best position $(\sigma,\jmath)$, and then update the velocity and position until we get the required position ($\delta =\alpha,\beta,\gamma$) that generates optimized PRN. 
An example of proposed pseudorandom number generation is explained in Fig.~\ref{fig:random number1}. 
Furthermore, Algorithm~\ref{al1} presents the pseudocode algorithm of the proposed optimized PRNG.

\begin{algorithm}[htbp]
\caption{The proposed optimized PRNG algorithm.}
\label{al1}
 \textbf{Require:} Pseudo-random number sequence $R_{u\times v}$
\begin{algorithmic}[1]
\State \textbf{Input:} Plain image $I_{u\times v}$, parameters $p,a,b$ for NIST-recommended EC P-256, and an integer $t$ with $1\leq t \leq p $.
\State Calculate the points $(x,y)$ on the EC P-256.
\State Set PSO parameters: $z,\varsigma_1,\varsigma_2,\tau_1,\tau_2,$ number of particles, dimensions, maximum iterations.
\State Set initial positions $(\alpha, \beta, \gamma)$ based on image features.
\State Initialize velocities.

\For{each iteration in PSO}
    \For{each particle $i$}
        \For{each pixel position $j$}
            \State Compute a random number: 
            $\varphi_i (j) = \alpha_i~x_{j} + \beta_i~y_{j} + \gamma_i ~\pmod{t}$
        \EndFor
        \State Calculate fitness value: $f(i) = \text{Entropy}(\varphi(i)) =-\sum P(\varphi)\text{log}_2 ({P}(\varphi))$
        \If {the fitness value is better then the personal best value}
        \State Set fitness value as the personal best value
        \State Set that position as personal best position $\sigma_i(j)$ 
        \EndIf
        \State Choose the position of particle having best fitness value as the global best position $\jmath(j)$
        \State Update velocity: $\nu_i(j+1) = z\nu_i(j)+\varsigma_1\tau_1(\sigma_i(j)-\delta_i(j))+\varsigma_2\tau_2(\jmath(j)-\delta_i(j))$
        \State Update position: $\delta_i(j+1) =\delta_i(j)+\nu_i(j+1)$ 
    \EndFor
\EndFor
\For{each pixel position $i$}
    \State Compute an optimized sequence:$\varphi(i) = \jmath_1x(i) + \jmath_2y(i) + \jmath_3~\pmod{t}$
\EndFor
\State \textbf{\com{Output:}} The required random number sequence $R_{u \times v}$.
\end{algorithmic}
\end{algorithm}

\begin{algorithm}[t!]
\caption{Digital fingerprinting algorithm.}
\label{al2}
\textbf{Require:} Digital fingerprinting code $C$.
\begin{algorithmic}[1]
\State \textbf{Input:} Plain image $I_{u,v}$, PRN $R_{u\times v}$, $\Omega$ (i.e. symbol set of $I$), and an integers $r$ with $r\in[2,\text{min}\{u,v\}]$.
\State Compute sum $\omega$ of pixel values of plain image $I$.
\For{\(i=1:u\)}
\For{\(j=1:v\)}
\State Apply diffusion: $D_{i,j} = I_{i,j} + R_{i,j}+\omega~\pmod{|\Omega|}$
\EndFor
\EndFor
\For{\(i = 1 : r : u\)}
    \For{\(j = 1 : r : v\)}
        \State Divide the diffused matrix $D$ into blocks each of size $r\times r$: $B_i = D_{i:i+r-1,~j:j+r-1}$
         \EndFor
\EndFor
\State Initialize permutation list $H \gets [1, 2, \dots, N]$, where $N$ represents number of blocks.
\For{\(i = 1 : 2 : N\)}
    \State Compute \(S = \sum_{(x, y) \in B_i} I(x, y)\),~
    where \( I(x, y) \in [0, 255] \) is the grayscale pixel intensity at position \( (x, y) \).
    \State Compute swapping index $a_i = (S \bmod (i-1)) + 1$
    \State Swap elements: $H[i] \leftrightarrow H[a_i]$
\EndFor
\State Rearrange Blocks according to permutation $H$.
\State Combine these blocks to form a matrix of size $u\times v$ as $D_{scrambled}$.
\State Traverse $D_{scrambled}$ in spiral order.
\State \textbf{\com{Output:}} The required digital fingerprinting $C$.
\end{algorithmic}
\end{algorithm}
\subsection{Diffusion Process}
Let $I_{u\times v}$ be a plain image of size ${u\times v}$, serving as plain image. Calculate $\omega$, the sum of pixels of the plain image $I_{u\times v}$. 
\begin{equation}
\omega = \sum_{i=1}^{u}\sum_{j=1}^{v} I_{i,j}.
\end{equation}
The $\omega$ is highly sensitive to changes in pixel values; even a change in a single pixel significantly changes the value of $\omega$. This attribute ensures minimal changes to the image, resulting in a significantly different output that makes the IEA highly secure against differential attacks.
Take a random number sequence $R_{u\times v}$ that we have generated in Section \ref{RNG1} to diffuse the image $I_{u\times v}$.  
The diffusion process makes the pixels of an image more random to increase its entropy.
Let $ \Omega $ be the symbol set of $ I $. We diffuse each pixel of the plain image $I_{u\times v}$ using random number sequence $R_{u\times v}$ according to the following equation:
\begin{equation}
D_{i,j}= I_{i,j}+R_{i,j}+\omega \pmod {{\color{black}|\Omega|}},
\end{equation}
where $i=1,2,\ldots,u$, and $j=1,2,\ldots,v$. We apply $\pmod{{\color{black}|\Omega|}}$ to limit the values of pixels of diffused images within the range 0 to $ {\color{black}|\Omega -1|}.$

 \subsection{Scrambling Process} 
In a plain image, the adjacent pixels typically exhibit a high correlation. This correlation must be broken down for better security so that attackers cannot predict any pattern in the image. We used the improved Sattolo algorithm to scramble the pixels of the image, making it difficult for attackers to identify any part of the image. 
We scrambled the diffused image block-wise. Dividing the image into blocks enables the parallel processing of encryption operations. Parallel processing algorithms can handle multiple blocks simultaneously, significantly increasing processing performance.
First, divide the diffused image into blocks $ B_i $, each of size $r \times r$. 
For the $N$ number of blocks $ B_i $,  generate a set of random numbers $H = \{h_1,h_2,...,h_N\}$ using the improved Sattolo algorithm. Rearrange the blocks $ B_i $, placing the block $i$ in position $h_{i}$ where $i =1,2,...,N.$ 
Then combine these blocks to form a matrix of size $u\times v$ (i.e. the size of a plain image $ I $) named $D_{scrambled}$.
Then, scramble the pixels of $D_{scrambled}$ in a spiral way to further minimize the correlation, which makes the scheme highly resistant to statistical attacks. Following the scrambling process, a highly random output is generated, which serves as the digital fingerprinting code used to verify the authenticity of the input data.

\begin{figure}
 	\centering
    \includegraphics[scale=0.8]{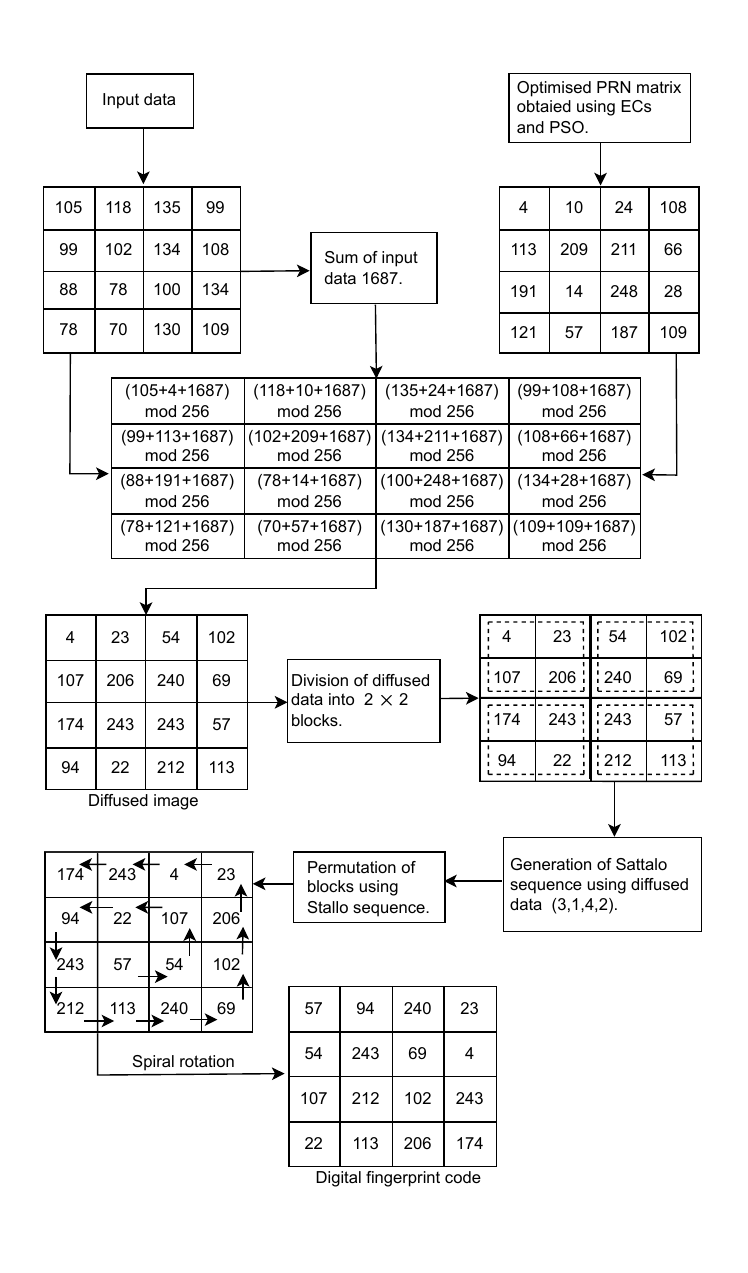}
 	\caption{An illustrative example of the proposed digital fingerprinting algorithm.}
 	\label{fig:image encryption}
 \end{figure}

\begin{figure}
	\centering
	\includegraphics[width= \textwidth]{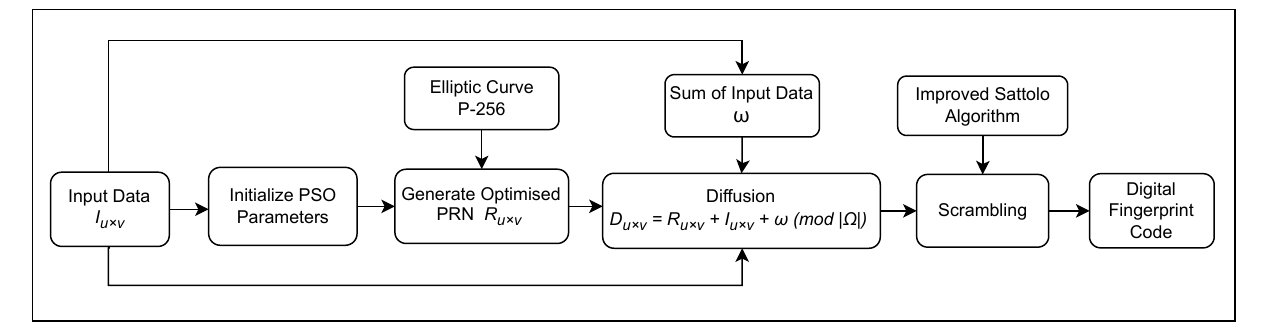}  
	\caption{Flow chart of the proposed digital fingerprinting algorithm.}
	\label{fig:flowchart}
\end{figure}

\bigskip
 An illustrative example that demonstrates the operational steps of the algorithm is depicted in Fig.~\ref{fig:image encryption}. 
 Fig.~\ref{fig:flowchart} presents the flow chart of the proposed optimized digital fingerprinting algorithm.
 Furthermore, the detailed procedural steps of the proposed 
fingerprinting algorithm are outlined in Algorithm~\ref{al2}.
\section{Security Analysis and Comparison of the Proposed Fingerprinting Algorithm}\label{analysis}
 
 In this section, a detailed security analysis utilizing a {\color{black}range} of tests, {\color{black}including} histogram analysis, correlation analysis, entropy analysis, differential attacks analysis, peak signal-to-noise ration analysis and chi-square test is conducted, to {\color{black}analyze} and compare the efficiency of the proposed digital fingerprinting algorithm. 
 
 We conducted experiments on the output as fingerprinting code generated using input as plain image 
 {\color{black} of size  $256 \times 256, 512\times 512 ~\text{and}~ 1024\times1024$ from the USC-SIPI Image Database}. To conduct our experiments, we utilized MATLAB$^\circledR$ R2024a on a system with an Intel$^\circledR$ Core$^\text{TM}$ i7-7500U CPU@2.70 GHz, 8 GB of RAM, and Windows 10.  For the analysis of the proposed algorithm, we used the initial parameters $z = 0.7, \varsigma_1 = 1.5, \varsigma_2 = 1.5, \tau_1 = 0.432, \tau_2 = 0.663$ of PSO and the NIST-recommended EC P-256 parameters include coefficients
$a$ and $b$, a base point $G$ with coordinates $(x_G, y_G)$ and an
order $n$, which is a large prime. The parameter values are given below:
\\$p=115792089210356248762697446949407573530086143415290314195533631308867097853951$, 
\\$n=115792089210356248762697446949407573529996955224135760342422259061068512044369$,
\\$a=115792089210356248762697446949407573530086143415290314195533631308867097853948$, \\$b=41058363725152142129326129780047268409114441015993725554835256314039467401291$,
\\$x_G=48439561293906451759052585252797914202762949526041747995844080717082404635286$,\\
$y_G=36134250956749795798585127919587881956611106672985015071877198253568414405109$. \\
A detailed analysis of the tests is given below.

\subsection{Analysis of the Proposed PRNG}
The NIST 800-22 test \cite{rukhin2001statistical} suite is used to evaluate the randomness of binary sequences.
 We generated 30 and 100 sequences using the random number generation scheme proposed in Section~\ref{RNG}, with the initial parameters $z = 0.7, \varsigma_1 = 1.5, \varsigma_2 = 1.5, \tau_1 = 0.432, \tau_2 = 0.663$ of PSO and a NIST-recommended EC P-256. We converted newly generated 30 and 100 sequences into binary form to perform the NIST analysis. The results of the NIST analysis for 30 and 100 sequences are given in Table~\ref{table:nist30}, which show that {\color{black} the sequences passed all the tests, which means that they are entirely random.}  
The random number sequences generated by the proposed generator passed the NIST tests.
We compared the results of 100 sequences with existing schemes in \cite{haider2024novel, paul2021design, talhaoui2021new, tutueva2020adaptive} and results are given in Table \ref{table:nistcomparision}. From outcomes of Table \ref{table:nistcomparision}, we
found that our all 100 sequences passed the NIST analysis, with a proportion of 1 in eleven different tests. In contrast, schemes \cite{haider2024novel},\cite{paul2021design}, \cite{talhaoui2021new}, and \cite{tutueva2020adaptive} achieved proportions of 1 for six, two, five, and three tests, respectively.
	 The proposed PRNG also achieved a proportion value greater than the passing proportion value of 0.96 in all tests. In contrast, the scheme in \cite{talhaoui2021new} failed the Random Excursions Test, Non Overlapping Template Test, and Overlapping Template Test,  with a proportion of 0.72, 0.93, and 0.89, respectively. 
Hence, the proposed PRNG not only passed every test but also achieved the highest success rate in maximum number of tests than the schemes in  \cite{haider2024novel, paul2021design, talhaoui2021new, tutueva2020adaptive}.

\begin{table*}[t!]
	\caption{NIST test results of pseodo-random number sequences generated by proposed optimized PRNG.}
	\centering
    \begin{tabular*}{\textwidth}{l @{\extracolsep{\fill}}lllll}
		\hline
		\multirow{2}{*}{\textbf{Test}}&\multicolumn{2}{c}{\textbf{No. of sequences = 30}}&&\multicolumn{2}{c}{\textbf{No. of sequences = 100}}\\
		\cline{2-3}\cline{5-6}
		&\textbf{Proportion}&\textbf{Pass}&&\textbf{Proportion}&\textbf{Pass}\\
		\hline
Frequency                 &0.97&$\checkmark$ &&1   &$\checkmark$\\
Block Frequency           &1   &$\checkmark$ &&0.97&$\checkmark$\\ 
Cumulative Sums           &0.97&$\checkmark$ &&1   &$\checkmark$\\
Cumulative Sums           &0.97&$\checkmark$ &&1   &$\checkmark$\\
FFT                       &1   &$\checkmark$ &&0.99&$\checkmark$\\
Runs                      &1   &$\checkmark$ &&1   &$\checkmark$\\
Longest Run               &1   &$\checkmark$ &&1   &$\checkmark$\\
Rank                      &1   &$\checkmark$ &&1   &$\checkmark$\\
Overlapping Template      &1   &$\checkmark$ &&0.99&$\checkmark$\\
Non Overlapping Template  &1   &$\checkmark$ &&1   &$\checkmark$\\
Universal                 &1   &$\checkmark$ &&1   &$\checkmark$\\
Random Excursions         &1   &$\checkmark$ &&1   &$\checkmark$\\
Random Excursions Variant &1   &$\checkmark$ &&1   &$\checkmark$\\
Approximate Entropy       &1   &$\checkmark$ &&1   &$\checkmark$\\
Linear Complexity         &1   &$\checkmark$ &&0.98&$\checkmark$\\
Serial                    &1   &$\checkmark$ &&1   &$\checkmark$\\
Serial                    &0.97&$\checkmark$ &&1   &$\checkmark$\\
\hline
	\end{tabular*}
	\label{table:nist30}
\end{table*}

\begin{table}[t!]
	\setlength{\tabcolsep}{2pt}
	\caption{A comparison of NIST test results for 100 sequences each of $10^6$ bits.}
	\centering
    \begin{tabular*}{\textwidth}{l @{\extracolsep{\fill}}lllll}
		\hline
		\multirow{2}{*}{\textbf{Test}}&\multicolumn{5}{c}{\textbf{Proportion}}\\
		\cline{2-6}
		&\textbf{Proposed}&\textbf{Ref.~}~\cite{haider2024novel}&\textbf{Ref.~}~\cite{paul2021design}&\textbf{Ref.~}~\cite{talhaoui2021new}&\textbf{Ref.~}~\cite{tutueva2020adaptive}\\
		\hline
		Frequency                  &1   &1   &0.99&0.98&0.99 \\
		Block Frequency            &0.97&1   &1   &0.99&0.98 \\ 
		Cumulative Sums            &1   &1   &0.99&1   &0.99  \\
		FFT                        &0.99&0.98&0.99&0.96&0.98   \\
		Runs                       &1   &1   &0.96&1   &0.99   \\
		Longest Run                &1   &1   &1   &0.99&1   \\
		Rank                       &1   &0.98&0.99&1   &1   \\
		Overlapping Template       &0.99&0.99&0.99&0.89&0.99  \\
		Non Overlapping Template   &1   &1   &0.99&0.93&0.99   \\
		Universal                  &1   &0.99&0.99&0.99&0.98    \\
		Random Excursions          &1   &0.98&0.98&0.72&0.98   \\
		Random Excursions Variant  &1   &0.99&0.98&0.97&1  \\
		Approximate Entropy        &1   &0.99&0.98&0.99&0.98  \\
	    Linear Complexity          &0.98&0.99&0.99&1   &0.99  \\
		Serial                     &1   &0.98&0.99&1   &0.99  \\
	
		\hline
	\end{tabular*}
	\label{table:nistcomparision}
\end{table}
%


 \subsection{Histogram Analysis}
\begin{figure}[t!]
 	\includegraphics[width= 1\linewidth]{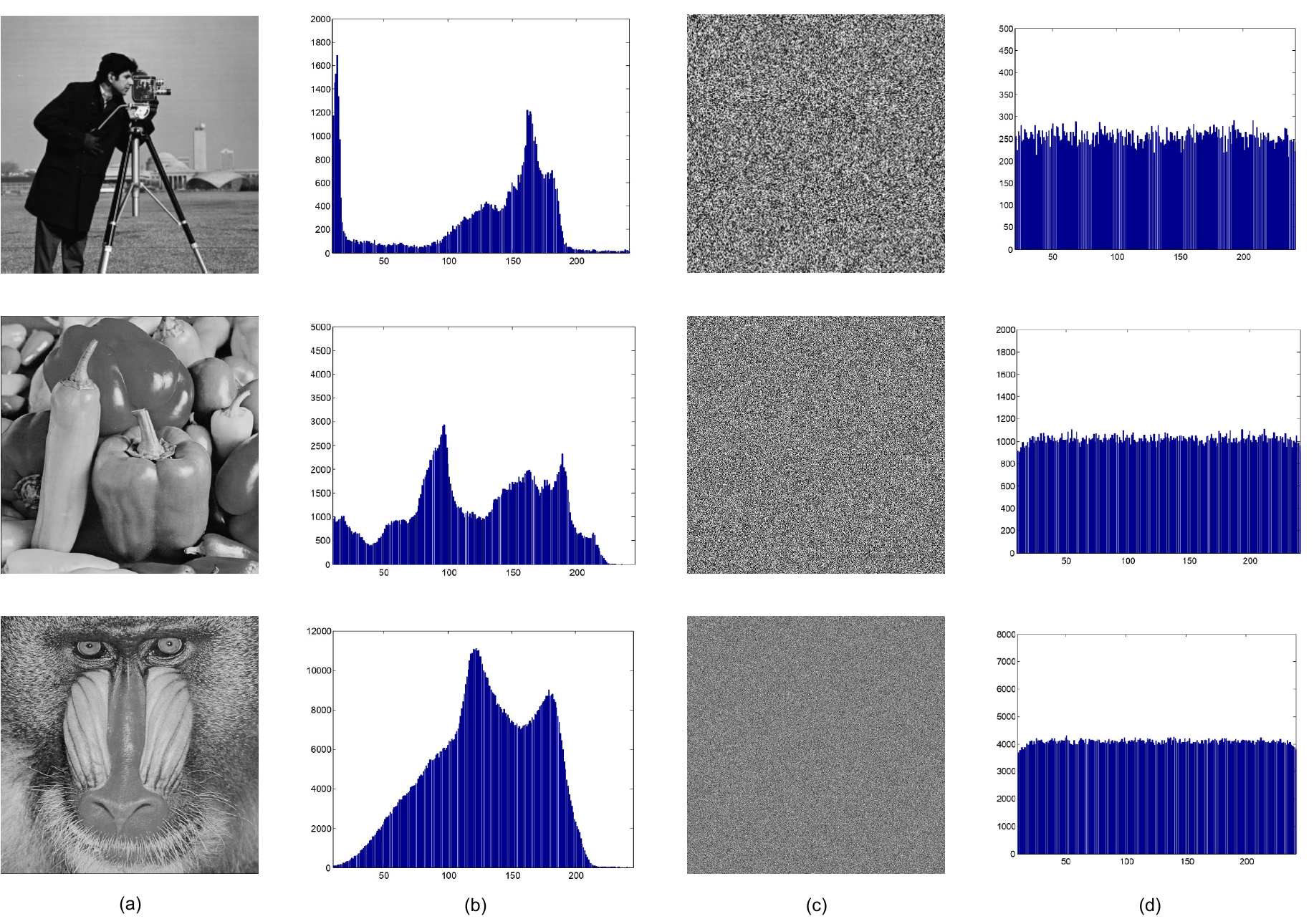}  
 	\caption{\color{black}Results of the histogram analysis: (a)input data; (b) histogram of the input data; (c) generated output; and (d) histogram of generated output.}
 	\label{fig:histogram}
 \end{figure}

 A robust fingerprinting algorithm should have a uniform histogram of the generated output, ensuring that the attacker cannot obtain any significant information.
  Fig.~\ref{fig:histogram} shows the histograms of the input data, including Cameraman$_ {(256\times256)}$, Pepper$_ {(512\times512)}$, and Mandrill$_ {(1024\times1024)}$ and their corresponding generated output. We noted that the histogram of the generated output is significantly different from the input and is uniform, so it is hard to reveal any helpful information that indicates the robustness of the proposed fingerprinting algorithm against statistical attacks. 
 \subsection{Entropy Analysis}
 The degree of randomness in the data is quantified using the information entropy. The entropy $H(Z)$ of a random variable $Z$ across a symbol set $\Omega$ is computed as:
 \begin{equation}
 H(Z)=-\sum_{z\in \Omega}{P}(z)\text{log}_2 ({P}(z)),
 \end{equation}
 where $P(z)$ is the probability of $z$ in $Z$.
For an 8-bit grayscale image, the optimal entropy is $\text{log}_{2}256 = 8$.
 Table~\ref{table:statistical_analysis} shows the entropy results of the generated output. The entropy of the input data and their corresponding generated output are $[0, 7.5237]$ and $[7.9969, 7.9998]$, respectively. 
\com{We compared our entropy values with existing state-of-the-art schemes~\cite{bilal2025efficient, sharmila2025secure, lu2025image, liu2025image, wang2025new, yamni2025lightweight, wang2025memristive, wang2025novel, miao2025image, nithya2025secure, wang2025real, teng2024multi, wang2024new, hadj2024image, mansoor2023haie, zhou2023multi, lai2023novel, gao2022fast, chen2020cryptanalysis, chai2019medical, MURTAZA2025104004, vismaya2025degn, liu2024fingerprint, li2018cryptanalysis,song2024batch,kong2024memristor,liang2023new, hao2023hybrid, li2021fingerprint,loukhaoukha2018efficient, hu2025enhanced, alghamazi2025biometric,shikder2025satellite,subramanian2024dynamical} and the results are shown in Table~\ref{table:comparison2}.
From Table~\ref{table:comparison2}, it is clear that the entropy of the output generated by the proposed fingerprinting algorithm is better than most of the existing schemes designed in~\cite{bilal2025efficient, sharmila2025secure, wang2025memristive, wang2025novel, nithya2025secure, hadj2024image, mansoor2023haie, zhou2023multi, lai2023novel, vismaya2025degn, li2024novel, wang2024new, song2024batch, li2021fingerprint, loukhaoukha2018efficient, hu2025enhanced, alghamazi2025biometric,shikder2025satellite}. These results demonstrate that the proposed fingerprinting algorithm generates output with a high level of randomness.}
 	
\subsection{Correlation Analysis }	
In a plain image, adjacent pixels typically exhibit a high correlation. Therefore, a cryptosystem must break this correlation to prevent cryptanalysts from deriving meaningful information from the generated cipher image. We calculated the correlation coefficient $\zeta(I,C)$ between plain image $I$ and digital fingerprinting
code $C$ using the following equation:
\begin{equation}
\zeta(I,C) = \frac{\frac{1}{P}\sum\limits_{i=1}^{P}(m_i-\bar{I})(n_i-\bar{C})}{\sqrt{\nu(I)\nu(C)}},
\end{equation} 
where $m_i$ and $n_i$ are the $i$-th pixel of plain image $I$ and generated output, $C$ respectively, and $P$ is the dimension of $I$. The symbols $\bar I$ and $\bar C$ are the mean of pixels of $I$ and $C$, respectively, while $\nu(I)$ and $\nu(C)$ are their variance. 
We computed the correlation coefficient for each generated output, and the results are given in Table~\ref{table:statistical_analysis}.
 The results show that the generated outputs are highly uncorrelated. 
 \com{We compared our results of correlation coefficients with existing state-of-the-art schemes~\cite{bilal2025efficient, sharmila2025secure, lu2025image, liu2025image, wang2025new, yamni2025lightweight, wang2025memristive, wang2025novel, miao2025image, nithya2025secure, wang2025real, teng2024multi, wang2024new, hadj2024image, mansoor2023haie, zhou2023multi, lai2023novel, gao2022fast, chen2020cryptanalysis, chai2019medical, MURTAZA2025104004, vismaya2025degn, liu2024fingerprint, li2018cryptanalysis,song2024batch,kong2024memristor,liang2023new, hao2023hybrid, li2021fingerprint,loukhaoukha2018efficient, hu2025enhanced, alghamazi2025biometric,shikder2025satellite,subramanian2024dynamical} and the results are presented in Table~\ref{table:comparison2}. 
The results show that the proposed digital fingerprinting
algorithm generates output with a minimal correlation coefficient compared to the schemes designed in~\cite{bilal2025efficient, liu2025image, wang2025memristive, nithya2025secure, mansoor2023haie, zhou2023multi, chen2020cryptanalysis, chai2019medical, loukhaoukha2018efficient, hu2025enhanced}. Hence, the proposed fingerprinting algorithm generates a highly uncorrelated output, which significantly improves the security of the proposed fingerprinting algorithm against statistical attacks.}


\subsection{Differential Attack Analysis}
A fingerprinting algorithm is considered secure if it generates a noticeably distinct output corresponding to a minimal change in input. The NPCR and UACI tests examine the resistance of an algorithm to differential attacks. The NPCR and UACI are calculated as follows:
\begin{equation}
\text{NPCR}(C_1,C_2) = \sum\limits_{\imath,\hbar}\dfrac{W(\imath,\hbar)}{u\times v }\times 100\%,
\end{equation}
\begin{equation}
\text{UACI}(C_1,C_2) =\dfrac{1}{u\times v} \sum\limits_{\imath,\hbar}\bigg[\dfrac{|C_1(\imath,\hbar)-C_{2}(\imath,\hbar)|}{255}\bigg]\times 100\% ,
\end{equation}
where
\begin{equation*}
W(\imath,\hbar)=
\begin{cases}
1 ;  & C_1(\imath,\hbar) \neq C_{2}(\imath,\hbar) \\
0 ; & otherwise.
\end{cases}
\end{equation*}	
Here, $C_1$ and $C_{2}$ are the generated outputs of plain images $I_{1,u\times v}$ and $I_{2,u\times v}$ that differ only by one pixel.
A cryptographic algorithm is secure against differential attacks for an image of size $a \times a$ where $a = 256; 512; 1024$ if it has NPCR (resp., UACI) at least 99.5693, 99.5893, and 99.5994 (resp., in the ranges $[33.2824, 33.6447]$, $[33.3730, 33.5541],$ and $[33.4183, 33.5088]$), respectively~\cite{azam2023towards}.
We arbitrarily alter one pixel value to compute the NPCR and UACI tests. The  NPCR and UACI values are given in Table \ref{table:statistical_analysis}. From Table \ref{table:statistical_analysis}, we observed that NPCR $\in$ [99.5789, 99.6189] and UACI $\in$ [33.3754, 33.6401], which is in an acceptable range. 
\com{We compared the NPCR and UACI values of the proposed fingerprinting algorithm with existing state-of-the-art schemes~\cite{bilal2025efficient, sharmila2025secure, lu2025image, liu2025image, wang2025new, yamni2025lightweight, wang2025memristive, wang2025novel, miao2025image, nithya2025secure, wang2025real, teng2024multi, wang2024new, hadj2024image, mansoor2023haie, zhou2023multi, lai2023novel, gao2022fast, chen2020cryptanalysis, chai2019medical, MURTAZA2025104004, vismaya2025degn, liu2024fingerprint, li2018cryptanalysis,song2024batch,kong2024memristor,liang2023new, hao2023hybrid, li2021fingerprint,loukhaoukha2018efficient,hu2025enhanced, alghamazi2025biometric,shikder2025satellite,subramanian2024dynamical} and results are shown in Table~\ref{table:comparison2}. From Table~\ref{table:comparison2} we see that the NPCR values (resp., UACI) of the schemes~\cite{sharmila2025secure,bilal2025efficient, gao2022fast} (resp.,~\cite{mansoor2023haie, loukhaoukha2018efficient, bilal2025efficient, sharmila2025secure,alghamazi2025biometric,shikder2025satellite}) are not in the acceptable range for some images, respectively. 
Hence, the proposed fingerprinting algorithm is more resistant to differential attacks compared to the most of the schemes listed in Table~\ref{table:comparison2}.}
\begin{table*}[t!]
	\setlength{\tabcolsep}{3pt}
	\caption{Statistical analysis of the proposed digital fingerprinting algorithm.}
	\centering
    \begin{tabular*}{\textwidth}{l @{\extracolsep{\fill}}lllllllll}
		\hline
		\multirow{2}{*}{\textbf{Input}} & \multirow{2}{*}{\textbf{Dimension}} & \multicolumn{2}{c}{\textbf{Entropy}} &
		\multicolumn{3}{c}{\textbf{Correlation}} && \textbf{NPCR} &\textbf{UACI} \\
		\cline{3-4} \cline{6-8} 
		& & \textbf{\(I\)} & \textbf{\(C\)} & & \textbf{H} & \textbf{V} & \textbf{D} &\% &\%\\
		\hline
5.1.09 & $256\times 256$ & 6.7093 & 7.9969 &&-0.0128&-0.0082& 0.0065&99.6094 &33.4565\\
5.1.10 & $256\times 256$ & 7.3118 & 7.9969 &&-0.0077&-0.0121&-0.0022&99.5956 &33.4914 \\
5.1.11 & $256\times 256$ & 6.4523 & 7.9975 &&-0.0060&-0.0025&-0.0031&99.5926 &33.5583 \\
5.1.12 & $256\times 256$ & 6.7057 & 7.9973 &&-0.0078&-0.0065&-0.0073&99.5789 &33.4070\\
5.1.13 & $256\times 256$ & 1.5438 & 7.9975 &&-0.0028&-0.0075&-0.0017&99.6094 &33.5191 \\
5.1.14 & $256\times 256$ & 7.3424 & 7.9976 &&-0.0050&-0.0151&-0.0047&99.5895 &33.6401 \\
All-white&$256\times 256$&0.0000&7.9974&&-0.0030&-0.0066&0.0073&99.6048&33.4750 \\
All-black&$256\times 256$&0.0000&7.9974&&-0.0037&-0.0031&0.0055&99.6094&33.4143 \\
5.2.08 & $512\times 512$ & 7.2010 & 7.9994 &&-0.0058&-0.0053& 0.0003&99.5907 &33.5411 \\
5.2.09 & $512\times 512$ & 6.9940 & 7.9993 &&-0.0044&-0.0109& 0.0032&99.5903 &33.4031 \\
5.2.10 & $512\times 512$ & 5.7056 & 7.9994 &&-0.0045&-0.0071&-0.0019&99.6189 &33.5469 \\
7.1.01 & $512\times 512$ & 6.0274 & 7.9993 &&-0.0067&-0.0056& 0.0036&99.5926 &33.4162 \\
7.1.02 & $512\times 512$ & 4.0045 & 7.9993 &&-0.0081&-0.0055& 0.0036&99.5995 &33.5422 \\
7.1.03 & $512\times 512$ & 5.4957 & 7.9994 &&-0.0048&-0.0061& 0.0020&99.5949 &33.4303 \\
7.1.04 & $512\times 512$ & 6.1074 & 7.9993 &&-0.0067&-0.0052& 0.0041&99.6178 &33.4977 \\
7.1.05 & $512\times 512$ & 6.5632 & 7.9993 &&-0.0059&-0.0038&-0.0011&99.5922 &33.4405 \\
7.1.06 & $512\times 512$ & 6.6953 & 7.9994 &&-0.0075&-0.0079&-0.0023&99.5926 &33.4950 \\
7.1.07 & $512\times 512$ & 5.9916 & 7.9993 &&-0.0047&-0.0085&-0.0024&99.5922 &33.4590 \\
7.1.08 & $512\times 512$ & 5.0534 & 7.9993 &&-0.0050&-0.0069& 0.0025&99.5936 &33.3961 \\
7.1.09 & $512\times 512$ & 6.1898 & 7.9994 &&-0.0036&-0.0026& 0.0016&99.5907 &33.4958 \\
7.1.10 & $512\times 512$ & 5.9088 & 7.9993 &&-0.0060&-0.0075& 0.0017&99.5975 &33.3754\\	
5.3.01 & $1024\times 1024$& 7.5237 & 7.9998 &&-0.0043&-0.0054& 0.0009&99.5800 &33.4826 \\
5.3.02 & $1024\times 1024$& 6.8303 & 7.9998 &&-0.0049&-0.0078& 0.0017&99.5832 &33.4533 \\
7.2.01 & $1024\times 1024$& 5.6415 & 7.9998 &&-0.0046&-0.0067& 0.0008&99.5861 &33.4683\\	

\hline
	\end{tabular*}
	\label{table:statistical_analysis}
\end{table*}

\begin{table}[t!]
	\caption{Comparison of proposed algorithm with some existing algorithms.}
    \setlength{\tabcolsep}{2.5pt}
	\centering
    \begin{tabular*}{\textwidth}{l @{\extracolsep{\fill}}lllllll}
		\hline
		 {\textbf{Algorithm}} &{\textbf{Size of}} & {\textbf{Entropy}} &
		\multicolumn{3}{c}{\textbf{Correlation}}&{\textbf{NPCR}} & {\textbf{UACI}}\\
		\cline{4-6} 
		&\textbf{Image}&& \textbf{H} & \textbf{V} & \textbf{D} & (\%)& (\%)\\
		\hline
	
Proposed & $256\times256$&7.9973&0.0061&0.0077&0.0047&99.5987&33.4952\\
\com{Hu et al.~(2025)~\cite{hu2025enhanced}}&
&7.9970&0.0412&0.0179&0.0104&99.6143&34.6586\\
\com{Alghamazi et al.~(2025)~\cite{alghamazi2025biometric}}&
&7.9960&0.0078&0.0040&0.0038&NA&NA\\
 Sharmila et al.~(2025)~\cite{sharmila2025secure}&
&7.9970&-0.0017&-0.0012&-0.0018&99.4400&30.1800\\
 Lu et al.~(2025)~\cite{lu2025image}&&7.9973&0.0012&0.0002 &0.0025&99.6030&33.4600\\
 Liu et al.~(2025)~\cite{liu2025image}&&7.9973&0.0057&0.0463 &0.0079&99.6150&33.4500\\
Wang et al.~(2025)~\cite{wang2025new}&&7.9974&0.0023&0.0031 &0.0021&99.6190&33.4612\\
 Yamni et al.~(2025)~\cite{yamni2025lightweight}&
&NA&0.0038&0.0014&0.0002&99.6093&30.4651\\
Bilal et al.~(2025)~\cite{bilal2025efficient}&& 7.9972 & 0.00655 & 0.0022  & 0.0067  & 99.5500 & 33.6650 \\
Wang et al.~(2025)~\cite{wang2025memristive}&&7.9915&-0.0024&-0.0165&-0.0089&99.6175&33.5075\\
Wang et al.~(2025)~\cite{wang2025novel}&&7.9972&0.0013&0.0010&0.0012&99.6064&33.4575\\
Miao et al.~(2025)~\cite{miao2025image}&&7.9973&0.0029&0.0027&0.0026&99.6161&33.4716\\
Nithya et al.~(2025)~\cite{nithya2025secure}&&7.9917&0.0024&0.0021&0.0017&NA&NA\\
Wang et al.~(2025)~\cite{wang2025real}&&7.9973&0.0023&0.0021&0.0015&99.6047&33.4601\\
\com{Subramanian et al.~(2024)~\cite{subramanian2024dynamical}} &&7.9987&-0.0025&-0.0032&-0.0025&99.6090&33.4640\\
Teng et al.~(2024)~\cite{teng2024multi}&&7.9974&0.0011&0.0008&0.0008&99.6133&33.4011\\
Wang et al.~(2024)~\cite{wang2024new}&& 7.9973 & 0.0024  & 0.0019 & 0.0019 & 99.6133 & 33.5420 \\
Hadj et al.~(2024)~\cite{hadj2024image}&& 7.9969 & 0.0038  & 0.0039  & 0.0001  & 99.6262 & 33.4218 \\
Mansoor and Parah~(2023)~\cite{mansoor2023haie}&& 7.9972 & 0.0032  & 0.0674  & 0.0013  & 99.6067 & 32.8967 \\
Zhou et al.~(2023)~\cite{zhou2023multi}&& 7.9972 & 0.0110 & 0.0072 & 0.0069 & 99.5972 & 33.3831 \\
Lai et al.~(2023)~\cite{lai2023novel}&& 7.9967 & 0.0010  & 0.0026  & 0.0024  & 99.6040 & 33.4669 \\
Gao et al.~(2022)~\cite{gao2022fast}&&7.9973&0.0021&0.0029&0.0023&99.5693&33.4635\\
Chen et al.~(2020)~\cite{chen2020cryptanalysis}&&7.9973&0.0121&0.0182&0.0141&99.6100&33.4590\\
Chai et al.~(2019)~\cite{chai2019medical}&&7.9982&0.0064&0.0096&0.0065&99.6060&33.4900\\

\hline  

Proposed&$512\times512$&7.9993&0.0058&0.0065&0.0025&99.5967&33.4683\\
\com{Shikder et al.~(2025)~\cite{shikder2025satellite}}&
&7.7568&NA&NA&NA&100&29.1800\\
Lu et al.~(2025)~\cite{lu2025image}&&7.9993&0.0010&0.0002 &-0.0013&99.6060&33.4587\\
Wang et al.~(2025)~\cite{wang2025new}&&7.9993&0.0022&-0.0025 &0.0030&99.6133&33.4703\\
Murtaza and Hayat~(2025)~\cite{MURTAZA2025104004}&& 7.9993 & 0.0033 & 0.0023 & 0.0013 & 99.6090 & 33.4710 \\
Bilal et al.~(2025)~\cite{bilal2025efficient}&& 7.9993 & 0.0006 & 0.0018 & 0.0019 & 99.5930 & 33.5690 \\
Nithya et al.~(2025)~\cite{nithya2025secure}&&7.9941&0.0433&0.0040&0.0076&NA&NA\\
Vismaya et al.~(2025)~\cite{vismaya2025degn}&&7.9990&0.0019&0.0019&0.0019&99.6105&30.5322\\
Liu et al.~(2024)~\cite{liu2024fingerprint}&&7.9993&0.0012&0.0015&0.0014&99.6062&33.4632\\
Li~(2024)~\cite{li2024novel}&&7.9023&-0.0015&0.0023 &0.0021&99.6101&33.4751\\
Teng et al.~(2024)~\cite{teng2024multi}&&7.9993&0.0011&0.0008&0.0008&99.6120&33.4433\\
Wang et al.~(2024)~\cite{wang2024new}&& 7.9992 & 0.0009 & 0.0018 & 0.0009 & 99.6137 & 33.5184 \\
Song et al.~(2024)~\cite{song2024batch}&& 7.9992 & 0.0089 & 0.0042 & 0.0009 & 99.6110 & 33.4600 \\
Kong et al.~(2024)~\cite{kong2024memristor}&& 7.9993 & 0.0022 & 0.0052 & 0.0016 & 99.6084 & 33.4572\\
Mansoor and Parah~(2023)~\cite{mansoor2023haie}&& 7.9992 & 0.0044 & 0.0721 & 0.0010 & 99.6000 & 32.9200 \\
Liang and Zhu~(2023)~\cite{liang2023new}&& 7.9993 & 0.0018 & 0.0015 & 0.0035 & 99.6114 & 33.4661 \\
Hao et al.~(2023)~\cite{hao2023hybrid}&& 7.9993 & 0.0021 & 0.0021 & 0.0030 & 99.5951 & 33.5224 \\
Gao et al.~(2022)~\cite{gao2022fast}&&7.9993&0.0021&0.0029&0.0023&99.5693&33.4635\\
Li~(2021)~\cite{li2021fingerprint}&&7.9989&0.0023&0.0044&0.0007&99.6100&33.4400\\
Chai et al.~(2019)~\cite{chai2019medical}&&7.9993&0.0021&0.0076&0.0035&99.6060&33.4360\\
Loukhaoukha et al.~(2018)~\cite{loukhaoukha2018efficient}&&7.9787&0.0106&0.0208&0.0175&99.6256&31.5815\\

 \hline
	\end{tabular*}
 	\label{table:comparison2}
 \end{table}


\subsection{Chi-Square Test}
The Chi-Square $(\chi^2)$ analysis examines the uniformity of the input data distribution, which is crucial to determine the randomness of the generated output. The more uniform the distribution of data, the more difficult it is for an attacker to intercept valid data. The chi-square value can be computed by
\(
   \chi^2= \sum_{i=0}^{255} (\frac{q_i-q}{q}),
\)
where $q_i$ is the number of pixels in the image that have value $i$, and \(
    q=\frac{u\times v}{256}.
\)
For an 8-bit grayscale image, at a significance level of 5\%, the $\chi^2$ value should be less than 293.24783. We computed the $\chi^2$ values of the output generated by the proposed method for the input images Pepper and Boat, and obtained values of 232.2734 and 229.4355, respectively. Since both values are less than 293.24783, they pass the test.
\begin{table}[t!]
\setlength{\tabcolsep}{13pt}
\caption{Comparison of $\chi^2$-value of the proposed algorithm with some existing algorithms.}
\centering
\begin{tabular*}{\textwidth}{l @{\extracolsep{\fill}}lllll}
\toprule
\multirow{2}{*}{\textbf{Image}}&\multicolumn{5}{c}{\textbf{$\chi^2$-value}}\\
\cline{2-6}
&Proposed
&Ref.~\cite{kong2024memristor} &Ref.~\cite{zhou2023multi} &Ref.~\cite{wang2024new} &Ref.~\cite{chen2024image}
\\
\hline
	Pepper&234.2734&223.1100&283.0859&243.7363&274.2969\\
	Boat  &229.4355&271.7500&241.4922&246.8066&269.2910\\
	
\hline
\end{tabular*}
\label{table:chi_square}
\end{table}	

\subsection{Collusion Resistance}
\com{The robustness of proposed fingerprinting algorithm against collusion attacks is assessed using several performance metrics:
\begin{itemize}
    \item {\bf Peak Signal-to-Noise Ratio (PSNR):} PSNR is used to evaluate the performance of a cryptographic algorithm by assessing the similarity between the input data and the output. It is calculated in decibels (dB). A robust encryption algorithm requires a PSNR value of less than 10 dB. However, the lower the PSNR value, the secure the algorithm.
    \item {\bf Structural Similarity Index (SSIM):} The structural similarity between two images is measures by the SSIM value, which ranges from 0 to 1. A value closer to 0 indicates a lower degree of similarity.
    \item {\bf Normalized Correlation (NC):} NC measures the similarity between input data and output, which ranges from 0 to 1. A number closer to zero implies a  lower degree of similarity.
    \item {\bf Bit Correct Ratio (BCR):} BCR is another metric that compares the similarity of two images. Similar to NC, BCR values range from 0 to 1, with lower values indicating less image similarity.
\end{itemize}
We computed the values of PSNR, SSIM, NC, and BCR between the input data and their corresponding outputs. The experimental results presented in Table~\ref{table:collusion} show that the outputs produced by our fingerprinting algorithm exhibit a high level of robustness. They meet or closely approach the optimal values for PSNR, SSIM, NC, and BCR, highlighting the robustness of our algorithm against collusion attacks. 
We also compared our PSNR results with some existing schemes and results are shown in Table \ref{table:psnr}. The results of our fingerprinting algorithm are better than those designed in \cite{mansoor2023haie, zhou2023multi, mahalingam2023dual}, which shows that the proposed fingerprinting algorithm is robust and secure.
Table \ref{table:ssim} compares the  SSIM values obtained by the proposed fingerprinting algorithm with some existing schemes.
The SSIM values of the proposed scheme are close to zero, are better than the schemes \cite{mansoor2023haie, mahalingam2023dual, vismaya2025degn}, showing a good modification of the information in the input data. Hence, our fingerprinting algorithm is robust against collusion attacks.}

\begin{table}[t!]
\caption {Results of PSNR, SSIM, NC, and BCR between input data and output of size $512 \times 512$.}
\centering
\begin{tabular*}{\textwidth}{l @{\extracolsep{\fill}}llll}
\toprule
\textbf{Image}&\textbf{PSNR}&\textbf{SSIM}&\textbf{NC}&\textbf{BCR}\\
\hline
Mandrill &9.49&0.0072&0.0008&0.50\\
Pepper   &8.86&0.0077&0.0009&0.50\\
Aeroplane&7.98&0.0052&0.0024&0.49\\
Boat     &9.26&0.0067&0.0008&0.50\\
Cameraman&8.37&0.0036&0.0026&0.49\\
	\hline
\end{tabular*}
\label{table:collusion}
\end{table}	

\begin{table}[t!]
\caption{Comparison of PSNR value of the proposed algorithm with some existing algorithms.}
\centering
\begin{tabular*}{\textwidth}{l @{\extracolsep{\fill}}llll}
\toprule
\multirow{2}{*}{\textbf{Image}}&\multicolumn{4}{c}{\textbf{PSNR (in dB)}}\\
\cline{2-5}
&Proposed &Ref.~\cite{mansoor2023haie}  &Ref.~\cite{zhou2023multi} &Ref.~\cite{mahalingam2023dual} \\
\hline
       Cameraman&8.37&8.51&8.40&8.39\\
       Mandrill  &9.49&9.85&9.49&9.72\\
       Pepper   &8.86&8.61&8.93&8.47\\
       Plane    &7.98&8.64&7.99&NA\\
       Boat     &9.26&9.79&9.25&8.98\\

\hline
\end{tabular*}
\label{table:psnr}
\end{table}	

\begin{table}[t!]
\caption{Comparison of SSIM value of the proposed algorithm with some existing algorithms.}
\centering
\begin{tabular*}{\textwidth}{l @{\extracolsep{\fill}}llll}
\toprule
\multirow{2}{*}{\textbf{Image}}&\multicolumn{4}{c}{\textbf{SSIM}}\\
\cline{2-5}
&Proposed &Ref.~\cite{mansoor2023haie}  &Ref.~\cite{mahalingam2023dual} &Ref.~\cite{vismaya2025degn}\\
\hline
       Boat     &0.0067&0.0098&0.0088&0.0091\\
       Cameraman&0.0036&0.0082&0.0092&NA\\
       Mandrill &0.0072&0.0096&0.0105&NA\\
       Pepper   &0.0077&0.0101&0.0090&NA\\
       Plane    &0.0052&0.0108&NA    &NA\\ 
\hline
\end{tabular*}
\label{table:ssim}
\end{table}

\subsection{Time Analysis}
Execution time is a critical factor in evaluating the efficiency of cryptographic algorithms, particularly in real-time and resource-constrained applications. An effective fingerprinting algorithm must maintain the balance between security strength and computational performance. 
We analyze the time complexity of the proposed PRNG.
Calculating points on the NIST-recommended elliptic curve P-256 over the prime field \( \mathbb{F}_p \) involves scalar multiplication, which has a time complexity of \( \mathcal{O}(\log p) \). The core computational cost arises from generating a pseudo-random number sequence of size \( u \times v \) using PSO, which requires \( \mathcal{O}(\tau_1 \cdot z \cdot uv) \) time, where \( \tau \) is the number of iterations of PSO and \( z \) is the number of particles. Each iteration involves evaluating the entropy of the sequence, which includes histogram computation and logarithmic operations, contributing additional but bounded overhead.
Other operations, including scrambling using the Sattolo algorithm, pixel sum computation, diffusion, and spiral-based final scrambling, are linear in image size, i.e., each requires \( \mathcal{O}(uv) \) time.
Since PSO dominates the computational workload, the total time complexity of the proposed cryptosystem is \( \mathcal{O}(\tau \cdot z \cdot uv) \). For small fixed values of parameters \( \tau \) and \( z \), this simplifies to \( \mathcal{O}(uv) \), indicating linear scalability with respect to image dimensions. 
We compared the time complexity of the proposed PRNG with several state-of-the-art EC-based PRNGs~\cite{hayat2019novel, ullah2021efficient, haider2023novel, haider2024novel}, as summarized in Table~\ref{table:time comparison}. The results clearly demonstrate that the proposed algorithm offers better efficiency, particularly when operating over large prime elliptic curves such as P-256.

\com{Furthermore, we evaluated the computation time of our fingerprinting algorithm on square images of size $\ell \times \ell$, with $\ell \in \{256, 512, 1024\}$. The encryption times for images of size $256\times256$, $512\times512$, and $1024\times1024$ were 0.1105, 0.2879, and 1.2605 seconds, respectively. To assess performance, we compared our fingerprinting algorithm with several recent schemes~\cite{hui2024event, chen2024image, wang2024new, liang2023new, mansoor2023haie, bilal2025efficient, MURTAZA2025104004, wang2025novel}. As shown in Table~\ref{table:time comparision 1}, our fingerprinting algorithm significantly outperforms these schemes in terms of computational efficiency, reducing the encryption time by up to 93\% for $256\times256$ images, 96\% for $512\times512$, and 95\% for $1024\times1024$ images. These results highlight the better speed and scalability of the proposed scheme.}

\begin{table}[t!]
    \caption{Time complexity comparison of proposed PRNG with state-of-the-art existing PRNGs.}
    \centering
    \begin{tabular*}{\textwidth}{l @{\extracolsep{\fill}}l}
        \toprule
        Algorithm & Time~Complexity \\
        \midrule
        Proposed & \(\mathcal{O}(uv) \)\\
    Ref.~\cite{hayat2019novel}& $ \mathcal{O}(p^2)$\\
     Ref.~\cite{ullah2021efficient} & $ \mathcal{O}(\ell p)$\\
        Ref.~\cite{haider2023novel} & $ \mathcal{O}(\ell p)$\\ 
        Ref.~\cite{haider2024novel} & $O(u\max{(n \log_2(p),v)})$ \\

        Ref.~\cite{gera2024image} & $\mathcal{O}(uv)$ \\
        Ref.~\cite{wang2024new} & $ \mathcal{O}(uv)$\\
        Ref.~\cite{liang2023new} & $ \mathcal{O}(12uv)$\\
        Ref.~\cite{zhou2023multi}& $ \mathcal{O}(20v)$\\
        Ref.~\cite{mansoor2023haie} & $ \mathcal{O}(20uv)$ \\
        Ref.~\cite{lai2023novel}& $\mathcal{O}(10uv)$\\
        \bottomrule
    \end{tabular*}

    \begin{tablenotes}
        \footnotesize
        \item * \( \ell \) is the length of the generated sequence, \( p \) is the prime of the underlying EC, \( \ell \leq p \), and \( n \) is the number of EC points generated.
    \end{tablenotes}
    \label{table:time comparison}
\end{table}
\begin{table}[t!]
\setlength{\tabcolsep}{35pt}
\caption{Encryption time comparison for different image dimensions.}
\centering
\begin{tabular}{c c c c}
\toprule
\multirow{2}{*}{\textbf{Algorithm}}&\multicolumn{3}{c}{\textbf{Image Dimension}}\\
\cline{2-4}
&$256\times256$& $512\times512$& $1024\times1024$\\
\hline
	Proposed&0.1105&0.2879&1.2605\\
	Ref.~\cite{mansoor2023haie}&1.4273&4.8852&-\\
	Ref.~\cite{liang2023new}&0.9399&2.8251&-\\
	Ref.~\cite{wang2024new}&0.9892&5.4024&-\\
	Ref.~\cite{chen2024image}&0.3325&0.7695&3.0847\\
	Ref.~\cite{hui2024event}&1.6700&6.5500&26.1200\\
	  Ref.~\cite{bilal2025efficient}&0.4447&-&-\\
        Ref.~\cite{MURTAZA2025104004}&1.1290&5.5210&-\\
        Ref.~\cite{wang2025novel}&0.1726&0.6918&2.8860\\
\hline
\end{tabular}
\label{table:time comparision 1}
\end{table}	
\section{Conclusion \com{and Outlook}}\label{con}
We proposed a novel optimized digital fingerprinting algorithm that integrates NIST-recommended ECs and the PSO algorithm to improve security and efficiency.   
The proposed fingerprinting algorithm comprises three primary phases: generation of an optimized pseudorandom number sequence, diffusion process, and scrambling process.
A new PRNG is introduced, where the initial sequence is generated from EC P-256 and optimized using PSO, with entropy used as a fitness function. The resulting PRN demonstrates high statistical randomness and are used for the diffusion process.
To improve confusion and eliminate spatial correlation, an improved version of the Sattolo algorithm is used during the scrambling phase. The effectiveness of the proposed algorithm is evaluated using multiple standard tests. The PRNG passes the NIST SP 800-22 randomness tests, and the generated output exhibits entropy values close to the ideal value of 8 for grayscale images. Correlation analysis reveals near-zero correlation coefficients, and the system meets the standard thresholds for NPCR and UACI, indicating strong resistance to differential attacks.
Comparative analysis demonstrates that the proposed digital fingerprinting algorithm not only strengthens cryptographic properties such as entropy, correlation, and differential resistance, but also improves time efficiency over existing state-of-the-art algorithms.
Future work will aim to refine the algorithm and extend its applicability to other data formats, including audio and video. In addition, we plan to evaluate its performance in real-time environments to assess its practical utility in various digital communication contexts.

\section*{Conflict of Interest Statement}
The authors declare that they have no conflict of interest regarding the publication of this manuscript.

\section*{Data Availability Statement}
The data will be made available from the corresponding author upon reasonable request.

\section*{Funding Statement}
The authors received no funding.

\bibliography{bibfile}	
\end{document}